\documentclass{article}

\usepackage{arxiv}

\usepackage[utf8]{inputenc}
\usepackage[T1]{fontenc}
\usepackage{CJKutf8} 
\usepackage{amsmath,amssymb}
\usepackage{graphicx}
\usepackage{subcaption}
\usepackage{booktabs}
\usepackage{hyperref}
\usepackage{url}
\usepackage{array}
\usepackage{multirow}
\usepackage{xcolor}
\usepackage[numbers]{natbib}
\usepackage{doi}
\usepackage{threeparttable}
\usepackage{microtype}
\usepackage{float}
\usepackage{placeins}
\usepackage{tikz}
\usetikzlibrary{arrows.meta}

\newcommand{\ja}[1]{\begin{CJK}{UTF8}{ipxm}#1\end{CJK}}

\title{Irodori-TTS v5 Technical Report}

\author{
  Chihiro Arata \\[4pt]
  \small Independent Researcher
}

\date{}
\predate{}
\postdate{\vskip -0.6em\noindent\rule{\linewidth}{0.4pt}}

\begin{document}
\maketitle

\begin{abstract}
We present Irodori-TTS v5, an open Japanese text-to-speech model.
It is a diffusion transformer trained with flow matching that generates the continuous
latents of an audio variational autoencoder (VAE).
A single model supports zero-shot voice cloning from up to 120 seconds of reference
audio, voice design from a free-form description of the speaker, style control from a
description of the delivery, local control through tags written inside the text, and
continuation of an existing recording.
It is trained on about 123{,}000 hours of speech whose captions and tags were written by
a fine-tuned audio language model.
On the Joyo Kanji Yomi Benchmark: Parakeet Edition, Irodori-TTS v5 reaches a reading
accuracy of 95.1\% without reference audio, the highest among the open models we
compare with.
We also release a MeanFlow-distilled model that generates in four steps without
classifier-free guidance and stays close to the 40-step model in reading accuracy and
speaker similarity.
Code and weights are available at \url{https://github.com/Aratako/Irodori-TTS} and
\url{https://huggingface.co/Aratako/Irodori-TTS-v5-Small}.

\end{abstract}

\section{Introduction}
\label{sec:introduction}
Open text-to-speech (TTS) models have improved quickly.
Most recent systems are autoregressive language models over discrete audio tokens, such
as Fish Audio S2~Pro~\cite{liao2026fishs2}, Fish Audio Drama~3~\cite{han2026drama3},
Qwen3-TTS~\cite{hu2026qwen3tts}, Sarashina2.2-TTS~\cite{liu2026sarashina}, and
T5Gemma-TTS~\cite{arata2026t5gemmatts}.
They clone a voice from a short recording, and several of them follow natural-language
instructions or tags written inside the text.
A second line of work generates speech without autoregression, by diffusion or flow
matching~\cite{eskimez2024e2tts,chen2024f5tts,zhu2026omnivoice}.
Within it, Echo-TTS~\cite{darefsky2025echo} showed that a diffusion transformer over
continuous audio latents, conditioned on text and on a long speaker reference through
joint attention, produces high-quality speech with a simple architecture.

Japanese is a demanding language for these models.
The reading of a kanji depends on its context, and since recent models read raw text
without a phonemizer, the model has to resolve it on its own; wrong readings remain a
characteristic error~\cite{liu2026sarashina}.
Most open models are also multilingual, with Japanese as one language among many, and
the controls that make speech expressive, such as describing a voice or a manner of
speaking in words, are less developed for Japanese than for English and Chinese.

This report describes Irodori-TTS v5, an open Japanese TTS model built on the design of
Echo-TTS.
It generates the continuous latents of an audio variational autoencoder (VAE) with a
diffusion transformer
trained by flow matching, and a single model accepts text together with any of the
following controls:
\begin{itemize}
  \item \textbf{Voice cloning} from one or more reference recordings, up to 120 seconds
  in total.
  \item \textbf{Voice design} from a Voice caption, a free-form description of the
  speaker, without any reference audio.
  \item \textbf{Style control} through a Style caption, which describes how the
  utterance is delivered and can be combined with either a designed or a cloned voice.
  \item \textbf{Tags} written inside the text, which control delivery and non-verbal
  sounds at the place where they are written.
  \item \textbf{Continuation} of an existing recording, which also extends generation
  beyond the 60 seconds of a single pass.
\end{itemize}

Three components support the model.
The first is an audio VAE derived from the DAC-VAE of
SAM~Audio~\cite{polyak2024moviegen,shi2025samaudio}, with a latent reduced to 32
dimensions and aligned with a self-supervised speech model, following
Semantic-VAE~\cite{niu2025semanticvae} and CALM~\cite{rouard2025calm}.
The second is an audio annotator, a fine-tuned audio language model that writes the
captions and tags of the training data, about 123{,}000 hours of speech, and reports
problems that are used to filter it.
The third is a MeanFlow distillation~\cite{geng2025meanflow,dotstts2026} that turns the
model into one that generates in four steps without classifier-free guidance; the
distilled model supports all controls except voice design.

On the Joyo Kanji Yomi Benchmark: Parakeet Edition, Irodori-TTS v5 reads kanji more
accurately than the open models we compare with, at 95.1\% reading accuracy without
reference audio.
In voice cloning, speaker similarity increases with the amount of reference audio up to
the full 120 seconds, and the four-step distilled model stays close to the 40-step
model in both reading accuracy and speaker similarity.

We release the code, including the training code and configurations, and the
weights of the model (Irodori-TTS v5 Small, 1.19\,B parameters), of the distilled model,
and of the audio VAE under the MIT
license.\footnote{Code: \url{https://github.com/Aratako/Irodori-TTS}. Models:
\url{https://huggingface.co/Aratako/Irodori-TTS-v5-Small},
\url{https://huggingface.co/Aratako/Irodori-TTS-v5-Small-MF},
\url{https://huggingface.co/Aratako/Semantic-DACVAE-Japanese-32dim}.}

\section{Architecture}
\label{sec:architecture}
\begin{figure}[t]
  \centering
  \resizebox{\linewidth}{!}{
\begin{tikzpicture}[x=0.0133cm, y=-0.0133cm, font=\sffamily\footnotesize,
  box/.style={draw=#1!70!black, fill=#1!18, rounded corners=2pt, align=center,
              inner sep=2pt, line width=0.5pt},
  inbox/.style={draw=black!50, fill=white, rounded corners=2pt, align=center,
                inner sep=2pt, line width=0.5pt},
  arr/.style={-{Latex[length=1.6mm]}, line width=0.5pt, draw=black!75},
  lab/.style={font=\sffamily\scriptsize, text=black!65}]
  \definecolor{cblue}{HTML}{2563EB}
  \definecolor{cgreen}{HTML}{16A34A}
  \definecolor{corange}{HTML}{EA580C}
  \definecolor{cgray}{HTML}{6B7280}
  \definecolor{cviolet}{HTML}{7C3AED}

  \foreach \y/\t/\s/\n in {180/Text with tags/what is spoken/itext,
                           250/Voice caption/who speaks/ivoice,
                           320/Style caption/how it is spoken/istyle,
                           390/Reference audio/voice cloning/iref,
                           460/Preceding audio/continuation/ipre}
    \node[inbox, minimum width=2.25cm, minimum height=0.62cm] (\n) at (88,\y)
      {\t\\[-2pt]{\scriptsize\color{black!60}\s}};

  \node[box=cblue, minimum width=2.5cm, minimum height=0.62cm] (btext) at (300,180) {Text backbone};
  \node[box=cblue, minimum width=2.5cm, minimum height=1.55cm] (bcap) at (300,285) {Caption backbone};
  \node[box=cgray, minimum width=2.5cm, minimum height=1.55cm] (benc) at (300,425) {Audio VAE\\encoder};

  \foreach \y/\t/\n in {180/Text projector/ptext, 250/Voice projector/pvoice,
                        320/Style projector/pstyle, 390/Speaker reference\\encoder/pspk,
                        460/Prefix encoder/ppre}
    \node[box=cgreen, minimum width=2.5cm, minimum height=0.62cm] (\n) at (525,\y) {\t};

  \foreach \y in {180,250,320,390,460} {
    \draw[arr] (170,\y) -- (205,\y);
    \draw[arr] (395,\y) -- (430,\y);
    \draw[line width=0.5pt, draw=black!75] (620,\y) -- (668,\y);
    \fill[black!75] (668,\y) circle[radius=0.035cm];
  }
  \draw[line width=0.5pt, draw=black!75] (668,180) -- (668,460);

  \node[box=cviolet, minimum width=2.9cm, minimum height=0.66cm] (dp) at (840,53)
    {Duration Predictor};
  \node[inbox, minimum width=2.9cm, minimum height=0.62cm] (noise) at (840,139)
    {Noisy latents $x_t$};
  \node[draw=corange!70!black, fill=corange!6, rounded corners=3pt, line width=0.5pt,
        minimum width=3.9cm, minimum height=2.2cm] (blk) at (840,305) {};
  \node[anchor=north west, inner sep=2pt] at (696,226) {Diffusion block};
  \node[anchor=north east, inner sep=2pt] at (984,226) {$\times N$};
  \node[box=corange, minimum width=3.55cm, minimum height=0.8cm] (attn) at (840,290)
    {Joint attention\\[-2pt]{\scriptsize\color{black!60}keys, values: frames + conditions}};
  \node[box=corange, minimum width=3.55cm, minimum height=0.5cm] (mlp) at (840,360) {SwiGLU MLP};
  \node[inbox, minimum width=2.9cm, minimum height=0.62cm] (euler) at (840,470)
    {Euler step\\[-2pt]{\scriptsize\color{black!60}with per-condition guidance}};
  \node[box=cgray, minimum width=2.9cm, minimum height=0.62cm] (dec) at (840,560)
    {Audio VAE decoder};
  \node[anchor=west] (wav) at (1010,560) {Waveform};

  \draw[arr] (dp) -- node[lab, right] {number of frames} (noise);
  \draw[arr] (noise) -- (blk.north);
  \draw[arr] (attn) -- (mlp);
  \draw[arr] (blk.south) -- node[lab, right] {velocity} (euler);
  \draw[arr] (euler) -- node[lab, right] {latents at $t = 0$} (dec);
  \draw[arr] (dec) -- (wav);
  \draw[arr] (668,290) -- (attn.west);

  \draw[arr, dashed] (645,180) -- (645,53) -- (dp.west);
  \node[lab, anchor=east, align=right] at (636,60) {text, speaker,\\and caption conditions};

  \node[inbox, minimum width=1.9cm, minimum height=0.62cm] (time) at (1090,305) {Flow time $t$};
  \draw[arr] (time) -- (blk.east);

  \draw[arr] (euler.east) -- (1190,470) -- (1190,139) -- (noise.east);
  \node[lab, rotate=90, anchor=north] at (1194,305) {repeat for $t = 1 \rightarrow 0$};

  \foreach \y/\c/\t in {530/cblue/pretrained language model, 552/cgreen/condition encoder,
                        574/corange/diffusion transformer, 596/cgray/audio VAE (separate model)} {
    \node[box=\c, minimum width=0.28cm, minimum height=0.18cm, inner sep=0pt] at (30,\y) {};
    \node[lab, anchor=west] at (44,\y) {\t};
  }
\end{tikzpicture}}
  \caption{Architecture of Irodori-TTS v5. The conditions are encoded separately, and the
  diffusion transformer attends to all encoded conditions in every block. The Duration
  Predictor sets the number of frames before sampling starts.}
  \label{fig:architecture}
\end{figure}
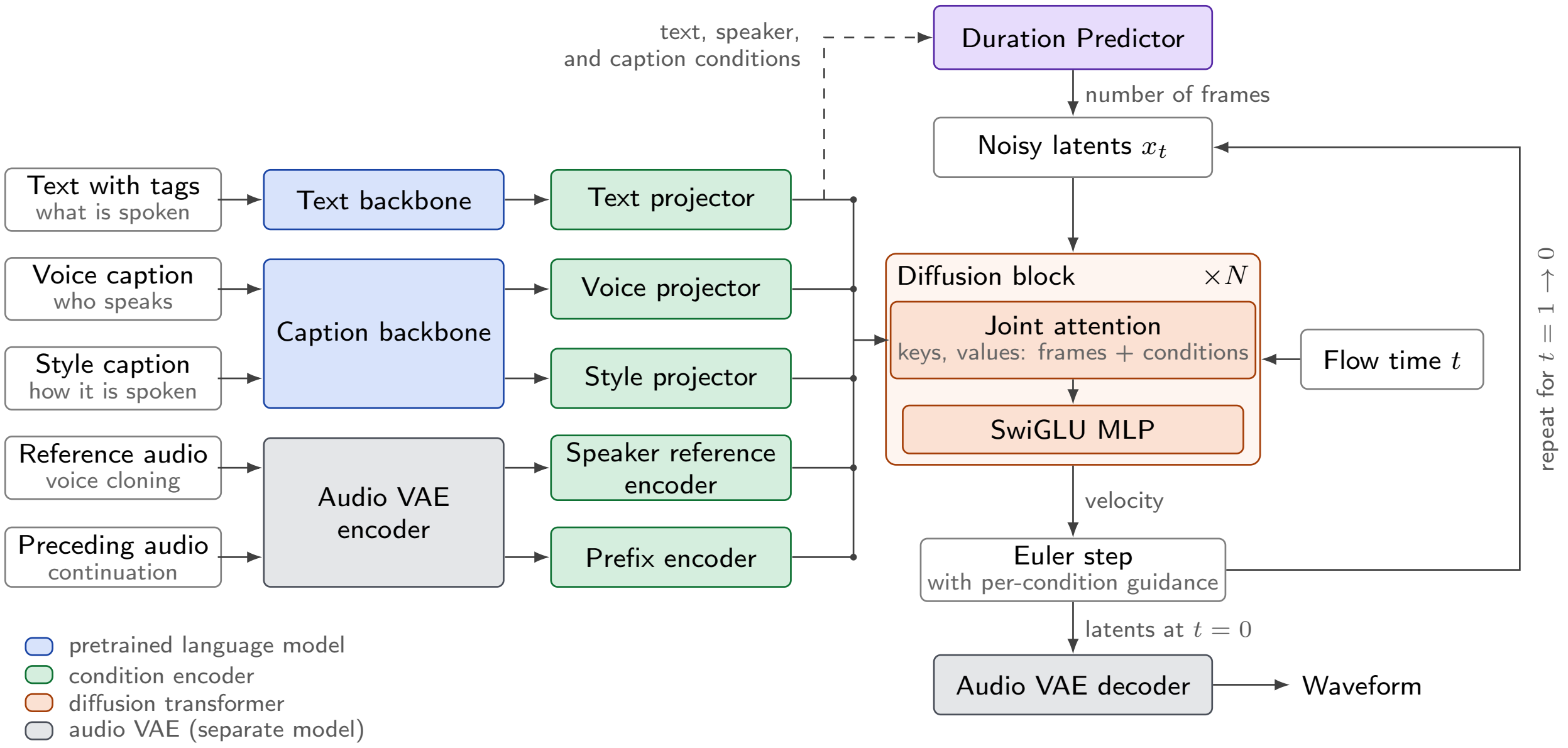

Irodori-TTS v5 generates speech as a sequence of continuous audio-VAE latents, which the
VAE decodes to a 48\,kHz waveform.
The generator is a diffusion transformer (DiT)~\cite{peebles2022dit} trained with flow
matching in its rectified flow form~\cite{lipman2022flowmatching,liu2022rectifiedflow},
and a separate
Duration Predictor estimates the length of the output from the text.
Figure~\ref{fig:architecture} gives an overview, and Appendix~\ref{app:hparams} lists
the sizes of the released model.

\subsection{Overview}
\label{sec:arch-overview}

The model takes five conditions (Table~\ref{tab:conditions}).
Only the text is required at inference; the others are optional.
The \emph{text} is what is spoken and may contain \emph{tags}, annotations that are not
spoken.
The speaker is chosen either by \emph{reference audio} or by a \emph{Voice caption}, a
free-form description of the voice.
A \emph{Style caption} describes how the utterance is delivered.
\emph{Preceding audio} is an existing recording that the model continues.

\begin{table}[t]
  \centering
  \caption{The five conditions of the model.}
  \label{tab:conditions}
  \small
  \begin{tabular}{llll}
    \toprule
    Condition & Input & Encoder & Used for \\
    \midrule
    Text    & Text with tags          & Text backbone and projector          & Spoken content \\
    Speaker & Reference audio latents & Speaker reference encoder            & Voice cloning \\
    Voice   & Voice caption           & Caption backbone and Voice projector & Voice design \\
    Style   & Style caption           & Caption backbone and Style projector & Delivery \\
    Prefix  & Preceding audio latents & Prefix encoder                       & Continuation \\
    \bottomrule
  \end{tabular}
\end{table}

\subsection{Audio VAE}
\label{sec:arch-vae}

Audio is represented by the latents of
Semantic-DACVAE-Japanese-32dim\footnote{\url{https://huggingface.co/Aratako/Semantic-DACVAE-Japanese-32dim}},
a variational autoencoder derived from the DAC-VAE released with
SAM~Audio~\cite{polyak2024moviegen,shi2025samaudio}.
DAC-VAE keeps the convolutional encoder and decoder of the Descript Audio
Codec~\cite{kumar2023dac} and replaces its residual vector quantizer with a Gaussian
bottleneck.
It encodes 48\,kHz audio at 25 latent frames per second.
Our variant reduces the latent from 128 to 32 dimensions per frame, which gives the
generator a smaller target to predict, and aligns the latent with the features of a
self-supervised speech model (Section~\ref{sec:train-vae}).

\subsection{Rectified Flow Transformer}
\label{sec:arch-model}

The rectified flow transformer follows the design of
Echo-TTS~\cite{darefsky2025echo}: each condition is encoded by its own encoder, and a
DiT attends to all encoded conditions while it denoises the latent sequence.
We keep the DiT block of Echo-TTS and change what surrounds it.
The byte-level text encoder is replaced by a pretrained language model, the Voice
caption and the Style caption are added as conditions, and a Duration Predictor sets
the length of the output.
The encoder of the preceding audio follows the latent-prefix encoder that Echo-TTS
introduces for block-wise generation.

\subsubsection{Condition Encoders}
\label{sec:arch-encoders}

\paragraph{Text and caption encoders.}
The text is encoded by a pretrained ModernBERT-Ja
backbone~\cite{warner2024modernbert,tsukagoshi2025modernbertja} followed by a small
projector.
Captions have a second backbone of the same architecture with its own weights.
The Voice caption and the Style caption pass through this backbone separately and have
separate projectors, so they remain two conditions that can be dropped or guided
independently.

\paragraph{Speaker reference and prefix encoders.}
The latents of the reference audio are grouped into patches of four frames and encoded
by a transformer; the mean of its output is prepended as a summary token.
The preceding audio of a continuation has an encoder of the same structure with its
own weights.

\subsubsection{Diffusion Transformer}
\label{sec:arch-dit}

The DiT predicts the velocity of the noisy latent sequence at a given flow time.
Each block consists of a joint attention layer and a SwiGLU
MLP~\cite{shazeer2020glu}, both modulated by the
flow time through a low-rank adaptive normalization~\cite{gupta2023walt}.
The attention uses query-key normalization~\cite{henry2020qknorm} and a gate on its
output~\cite{qiu2025gatedattention}.

In the joint attention, queries come from the target frames, and keys and values are
the concatenation of the target frames and the five encoded conditions, each condition
with its own key and value projections.
One attention operation thus serves as self-attention and as cross-attention to all
conditions.
Because the conditions stay separate sequences inside the attention, any subset of them
can be removed by masking its keys.
This is what allows a condition to be absent, and it gives classifier-free guidance a
separate unconditional branch for each condition
(Section~\ref{sec:arch-sampling}).
The same holds for the two captions: the Voice caption says who speaks and the Style
caption says how, and keeping them apart lets a Style caption be combined with either a
described voice or a cloned one.
Rotary position embeddings~\cite{su2021roformer} are applied to half of the attention
heads.
The target frames and the preceding audio share one time axis, so that the model
continues exactly where the preceding audio ends; the other conditions carry no
position.

\subsubsection{Duration Predictor}
\label{sec:arch-duration}

A flow model generates a sequence of a fixed length, so the number of frames must be
known before sampling starts.
Echo-TTS does not predict it: its base model always generates a zero-padded 30-second
sequence.
We instead predict the length from the text, which lets one model cover utterances of
any length up to 60 seconds without spending computation on padding.

The Duration Predictor is a small network on top of the encoded text.
Every text token predicts its own duration, and the length of the utterance is the sum
over the tokens, so the prediction grows with the text.
The speaker and caption conditions modulate the token durations, since the same text
takes a different time for a different speaker or delivery.
Tags do not fit a plain sum over tokens and are treated according to their meaning
(Section~\ref{sec:arch-text}).
A free-form tag such as \texttt{[long pause]} describes one event whose duration does
not depend on how many words describe it, so its tokens are pooled into a single unit
with one duration.
A scoped tag such as \texttt{<slow>} is not spoken; it has no duration of its own and
instead scales the durations of the text it encloses by a predicted rate.
The predicted length can be scaled or overridden by the user.

\subsection{Inputs and Controls}
\label{sec:arch-text}

\paragraph{Text.}
The model reads text without a phonemizer or any other language-specific front end:
the text is tokenized with the subword tokenizer of ModernBERT-Ja.
Kanji readings, which depend on context in Japanese, are therefore resolved by the
model itself.

\paragraph{Tags.}
Two kinds of tags can be written inside the text, in the format of Fish Audio
Drama~3~\cite{han2026drama3}.
A \emph{free-form tag} is a short English description in square brackets, such as
\texttt{[soft breathy giggle]}.
It describes a non-verbal sound or a manner of delivery at the place where it is
written, and is tokenized like ordinary text, so it is not limited to a fixed list.
A \emph{scoped tag} encloses the span of text it applies to.
There are seven: \texttt{whisper}, \texttt{emphasis}, \texttt{soft}, \texttt{fast},
\texttt{slow}, \texttt{stress}, and \texttt{forceful}, each with an opening and a
closing control token.

\paragraph{Captions.}
The Voice caption and the Style caption are free-form descriptions in Japanese or
English, written as full sentences or as a list of keywords.
The Voice caption describes the speaker, for example age, gender, pitch, and timbre,
and generates a voice without any reference audio (\emph{voice design}).
The Style caption describes the delivery of the utterance, for example emotion, pace,
and manner of speaking.

\paragraph{Reference audio.}
Voice cloning takes one or more reference clips of a speaker, up to 120 seconds in
total, and needs no transcript of them.
Reference audio and a Voice caption are two ways to specify the same thing, the
speaker, and one utterance uses one of them.

\paragraph{Preceding audio.}
Continuation takes an existing recording and its transcript and generates the speech
that follows, in the same voice and recording conditions.
It is also how texts longer than one generation are produced: each piece is generated
as a continuation of the audio before it.

\paragraph{Combining controls.}
The controls act at different ranges.
The Voice caption or the reference audio fixes the speaker, the Style caption sets the
delivery of the whole utterance, and tags change the delivery locally, at the place
where they are written.
They can therefore be combined: a designed or cloned voice can be given a Style caption
for the overall mood and tags for what changes within the utterance.
Table~\ref{tab:control-examples} shows examples.

\begin{table}[t]
  \centering
  \caption{Examples of the controls, alone and combined.}
  \label{tab:control-examples}
  \small
  \begin{tabular}{lp{0.74\linewidth}}
    \toprule
    Control & Example \\
    \midrule
    Voice caption & An adult man with a warm, smooth, low-pitched voice. \\
    Style caption & \ja{落ち着いた丁寧な話し方。一定のペースで、明瞭に語る。} \\
    Free-form tags & \texttt{[hesitant, shy]}\ja{あの……}\texttt{[soft inhale]}\ja{これ、受け取ってもらえますか。} \\
    Scoped tags & \texttt{[stern, commanding]}\ja{いいか、}\texttt{<emphasis>}\ja{必ず時間通りに}\texttt{</emphasis>}\ja{来い。} \\
    \midrule
    Combined & Voice caption: A young woman with a bright, clear, slightly high-pitched voice. \\
             & Style caption: Cheerful and energetic, speaking briskly with crisp articulation. \\
             & Text: \texttt{[cheerful, animated]}\ja{おはようございます！今日も一日、よろしくお願いします。} \\
    \bottomrule
  \end{tabular}
\end{table}

\subsection{Sampling and Guidance}
\label{sec:arch-sampling}

Starting from Gaussian noise of the predicted length, the latent sequence is obtained
by integrating the predicted velocity from $t = 1$ (noise) to $t = 0$ (data) with Euler
steps, 40 by default.
One generation covers up to 60 seconds.

We use classifier-free guidance~\cite{ho2022cfg} with an independent term for every
condition.
Let $v(c)$ be the velocity with all given conditions and $v(c_{\setminus k})$ the
velocity with condition $k$ removed.
The guided velocity is
\begin{equation}
  \hat{v} = v(c) + \sum_{k} g_k(t) \bigl( v(c) - v(c_{\setminus k}) \bigr),
  \qquad g_k(t) = s_k \, \mathbf{1}[t \ge \tau_k],
  \label{eq:cfg}
\end{equation}
where $s_k$ is the guidance scale of condition $k$.
Following the idea of restricting guidance to an interval of the sampling
trajectory~\cite{kynkaanniemi2024interval}, each term has its own interval and is
applied only at flow times $t \ge \tau_k$.

Tags need separate treatment, because they are part of the text: removing the text
also removes them, so Eq.~\eqref{eq:cfg} alone cannot guide them independently of the
spoken words.
We therefore split the text term in two.
Let $c_{\text{plain}}$ be the conditions with all tags removed from the text while the
spoken words stay.
The text term of Eq.~\eqref{eq:cfg} becomes
\begin{equation}
  g_{\text{text}}(t) \bigl( v(c_{\text{plain}}) - v(c_{\setminus \text{text}}) \bigr)
  + g_{\text{tag}}(t) \bigl( v(c) - v(c_{\text{plain}}) \bigr),
  \label{eq:cfg-tag}
\end{equation}
where the first part guides the words and the second part guides the tags, each with
its own scale and interval.
Where $g_{\text{tag}}(t) = g_{\text{text}}(t)$ this is the ordinary text term; a larger
tag scale makes the tags act more strongly without changing how closely the words are
followed.
The split costs one additional branch, the text without its tags.
The default scales and intervals are listed in Appendix~\ref{app:hparams}.

\section{Training}
\label{sec:training}
The audio VAE is trained first and then frozen.
The rectified flow transformer is then trained on its latents in three phases: the flow
model, the Duration Predictor, and an optional distillation into a few-step model.
Appendix~\ref{app:hparams} lists the hyperparameters of the three phases.

\subsection{Audio VAE}
\label{sec:train-vae}

We fine-tune the released DAC-VAE on about 20{,}000 hours of audio: about 19{,}000 hours
of Japanese speech and about 1{,}000 hours of speech in other languages, with a very
small amount of music and environmental sound.
The encoder, the bottleneck, and the decoder are all trained, with the objective of the
Descript Audio Codec~\cite{kumar2023dac}, that is, a multi-scale mel-spectrogram
reconstruction loss, an adversarial loss with multi-period and multi-band spectrogram
discriminators, and a feature-matching loss, together with the KL term of the VAE.
The watermarking branch of the original model is not used.

In addition, we distill a self-supervised speech model into the latent, following
Semantic-VAE~\cite{niu2025semanticvae} and CALM~\cite{rouard2025calm}.
The features of the 23rd layer of a frozen WavLM-Large~\cite{chen2022wavlm}, the layer
that Semantic-VAE uses, are interpolated to the frame rate of the latent and passed
through a small projection, and a cosine-similarity loss aligns the latent with them.
Semantic-VAE reports that such alignment makes the latent easier for a downstream TTS
model to learn.

The 32-dimensional model was obtained in two stages.
We first fine-tuned the model with its original 128-dimensional latent, and then
replaced the bottleneck with a 32-dimensional one and continued training of the whole
model for 300{,}000 steps.

\subsection{Rectified Flow Transformer}
\label{sec:train-model}

The rectified flow transformer is trained on the latents of the frozen audio VAE.

\subsubsection{Data and Annotation}
\label{sec:train-data}

\paragraph{Data.}
The training data is an internal collection of about 96{,}000
hours of Japanese speech and about 27{,}000 hours of English speech, measured after
processing and filtering.
A clip is at most 60 seconds long.
The processing differs between sources, but in general consists of segmentation into
clips, removal of segments in which music or singing overlaps the speech, detected
with the audio event detection of FireRedVAD~\cite{xu2026fireredasr2s}, and, for part of
the data, removal of background sound with a Mel-Band
RoFormer~\cite{wang2023melbandroformer} and assignment of speaker labels by
diarization~\cite{medennikov2026nemotron}.
Speaker labels are what make voice cloning trainable: the reference audio of a clip is
taken from other clips of the same speaker.

\paragraph{Annotation.}
The captions and tags come from an audio annotator that we built for this purpose by
fine-tuning Qwen3-Omni~\cite{xu2025qwen3omni}.
Given a clip and its transcript, the annotator writes a Voice caption and a Style
caption and returns the transcript with tags inserted.
It also reports problems of the clip in words, such as a mismatch between the audio and
the transcript, background noise or music, or the presence of more than one speaker.
We annotated the whole collection and used these reports to filter it.
The captions were then rephrased by text language models into several variants per
clip, in Japanese and in English and in different forms such as full sentences and
keyword lists; training picks one variant at random each time a clip is read.

\subsubsection{Phase 1: Rectified Flow}
\label{sec:train-rf}

The first phase trains everything except the Duration Predictor, including the two
pretrained backbones.

\paragraph{Initialization.}
Training starts from the weights of our previous model, Irodori-TTS
v4.1 Small\footnote{\url{https://huggingface.co/Aratako/Irodori-TTS-v4.1-Small}}, which
has the same overall architecture but a single caption condition and no continuation.
The components that are new in v5 are initialized from existing ones where possible:
the caption backbone from the text backbone, the Voice and Style caption paths from the
single caption path, and the prefix encoder from the speaker reference encoder.

\paragraph{Objective.}
For a clean latent sequence $x_0$, Gaussian noise $\epsilon$, and a flow time
$t \in (0, 1)$, the model is trained on the straight path between data and noise,
\begin{equation}
  x_t = (1 - t)\, x_0 + t\, \epsilon, \qquad
  \mathcal{L}_{\text{RF}} = \mathbb{E}\, \bigl\| v_\theta(x_t, t, c) - (\epsilon - x_0) \bigr\|^2 ,
\end{equation}
with $t$ drawn from a logit-normal distribution~\cite{esser2024sd3}.
The squared error is averaged over the frames of each utterance before it is averaged
over the batch, so that every utterance has the same weight whatever its length.

\paragraph{Conditions.}
Conditions are dropped at random, independently of each other, which is what allows the
per-condition guidance of Section~\ref{sec:arch-sampling}.
The text and the speaker source are each dropped with probability 0.1, and the Style
caption with probability 0.1, or 0.3 when the text contains a scoped tag.
With probability 0.1 all tags are removed from the text while the words stay, which
provides the additional branch for tag guidance.
The speaker source of a clip is either its Voice caption or its reference audio: a clip
that has both uses only one of them, so the two are never seen together.
Preceding audio is never dropped.
The reference audio is assembled from other clips of the same speaker, concatenated up
to a random length between 1 and 120 seconds.
Continuation is learned from the same data: in about one tenth of the cases a window
of the clip is the target, the audio directly before it is the preceding audio, and the
loss covers only the target window.

\paragraph{Schedule.}
We train for one million steps with a global batch size of 1{,}280 clips.
The weight matrices outside the pretrained backbones are optimized with
Muon~\cite{jordan2024muon}, and the backbones and all remaining parameters with
AdamW~\cite{loshchilov2017adamw}.
The learning rate follows a warmup-stable-decay learning-rate
schedule~\cite{hu2024minicpm,hagele2024scaling}: after a short warm-up the
learning rate is held constant, and it decays over the last 200{,}000 steps.
During the stable part the model sees the whole collection.
During the decay it is trained on a higher-quality subset of about 50{,}000 hours of
Japanese and about 1{,}000 hours of English.
The two later phases use this subset as well.

\subsubsection{Phase 2: Duration Predictor}
\label{sec:train-duration}

The second phase adds the Duration Predictor and trains only it; the flow model is
frozen.
The target is the number of frames of the whole clip, and the loss is a Huber loss on
$\log(1 + L)$, where $L$ is the number of frames.
The speaker and caption conditions are dropped at random here as well, so that the
predictor works with any subset of them.
This phase needs no noise and no pass through the diffusion blocks, and takes about
200{,}000 steps with a global batch size of 640.

\subsubsection{Phase 3: MeanFlow Distillation}
\label{sec:train-meanflow}

The rectified flow model needs 40 sampling steps, each with several guidance branches.
To reduce this cost we distill it into a MeanFlow model~\cite{geng2025meanflow}, which
predicts the \emph{average} velocity $u_\theta(x_t, r, t, c)$ over an interval of flow
time from $t$ down to $r$ instead of the velocity at $t$, so that one evaluation
replaces many small steps.
We use the CFG-aware MeanFlow distillation of dots.tts~\cite{dotstts2026}, and our
implementation is based on theirs.

In this method the target comes from the frozen rectified flow model, which acts as a
teacher.
For a noisy latent $x_t$ and a pair $r < t$, the teacher integrates $x_t$ from $t$ to
$r$ in 40 Euler steps, which gives $x_r$, and the student is regressed on
\begin{equation}
  u^{\ast} = \frac{x_t - x_r}{t - r}.
\end{equation}
The teacher steps use classifier-free guidance, in our case the per-condition guidance
of Section~\ref{sec:arch-sampling} with its default scales.
Because the guidance is part of the target, the student is sampled without guidance:
one generation takes four evaluations of the network in place of 40 steps with several
branches each.
In half of the cases $r = t$ and the target is the rectified flow target of Phase~1,
which anchors the student to the instantaneous velocity.

The student is the teacher network with one addition, an embedding of the interval
length $t - r$.
Only its diffusion transformer is trained, for 50{,}000 steps with a global batch size
of 1{,}024.
The condition encoders and the Duration Predictor are shared with the teacher, so both
models predict the same length for the same input.
The distillation does not use Voice captions, and the distilled model therefore does
not support voice design; the other controls are unchanged.

\section{Evaluation}
\label{sec:evaluation}
We evaluate reading accuracy against other open models, voice cloning as a function of
the amount of reference audio, and the few-step MeanFlow model against the rectified
flow model.
All results are from automatic metrics.
None of the evaluation sets is part of the training data.

\subsection{Setup}
\label{sec:eval-setup}

\paragraph{Reading accuracy.}
Japanese text cannot be read aloud without choosing a reading for every kanji, and
wrong readings are a characteristic error of Japanese TTS.
We measure reading accuracy with the Joyo Kanji Yomi Benchmark: Parakeet
Edition~\cite{liu2026sarashina,parakeet2026jkyb} (JKYB-Parakeet), which covers 4{,}512
pairs of a joyo kanji and one of its readings with three sentences each, 13{,}536
sentences in total.
The generated speech is transcribed to kana with the automatic speech recognition
(ASR) model kana-whisper~\cite{liu2026sarashina}.
\emph{Reading accuracy} is the share of sentences in which the target kanji is read
correctly, \emph{Target Kana-CER} is the character error rate on the reading of the target, and
\emph{Sentence Kana-CER} that on the whole sentence.
\emph{Text CER} is the character error rate of a transcript by Whisper
large-v3-turbo~\cite{radford2022whisper} against the input text.
For the comparison of our own models we also report Sentence Kana-CER and Text CER on
the 5{,}000 sentences of JSUT BASIC5000~\cite{sonobe2017jsut}, with the same two ASR models.

\paragraph{Compared models.}
We compare with open models that support Japanese: Fish Audio
Drama~3~\cite{han2026drama3}, Fish Audio S2~Pro~\cite{liao2026fishs2},
Sarashina2.2-TTS~\cite{liu2026sarashina}, OmniVoice~\cite{zhu2026omnivoice},
T5Gemma-TTS~\cite{arata2026t5gemmatts}, and Qwen3-TTS~\cite{hu2026qwen3tts} in its two
sizes.
Every model is run with its official implementation and default sampling settings
(Appendix~\ref{app:baselines}), and all outputs are scored with the same evaluation code and ASR models.
Each model is evaluated without reference audio and with one reference utterance, the
same for all models, taken from the JVS corpus~\cite{takamichi2019jvs} and given
together with its transcript where a model takes one.
The Qwen3-TTS checkpoints we use (Base) require reference audio and are evaluated in
that condition only.
Our model uses 40 sampling steps and the default guidance scales, with no captions and
no tags.

\paragraph{Voice cloning.}
Speaker similarity is measured on JVS with all 100 speakers, five target texts, and
references of four lengths: one utterance, and about 30, about 60, and 120 seconds
obtained by concatenating utterances of the speaker, each set containing the shorter
ones.
We embed the generated speech with CAM++~\cite{wang2023campp} and
ERes2Net~\cite{chen2023eres2net} and report the cosine similarity to the centroid of ten
held-out natural utterances of the speaker, and the top-1 accuracy of identifying the
speaker among the 100.
The target of the comparison is thus the same for all reference lengths.

\paragraph{Runs.}
Every condition is generated five times with seeds 0 to 4, and we report the mean and
the sample standard deviation over the five runs.
The exception is Fish Audio Drama~3, whose five runs are unseeded
(Appendix~\ref{app:baselines}).

\subsection{Japanese Reading Accuracy}
\label{sec:eval-reading}

\begin{table}[t]
  \centering
  \caption{Reading accuracy on JKYB-Parakeet (13{,}536 sentences), in percent; mean and
  standard deviation over five runs. Within each condition, models are ordered by
  reading accuracy and the best value is in bold. $^{\dagger}$Not an officially
  supported mode of this model.}
  \label{tab:jkyb}
  \footnotesize
  \setlength{\tabcolsep}{5pt}
  \begin{tabular}{lrrrr}
    \toprule
    Model & Reading acc. $\uparrow$ & Target Kana-CER $\downarrow$ & Sent.\ Kana-CER $\downarrow$ & Text CER $\downarrow$ \\
    \midrule
    \multicolumn{5}{l}{\emph{Without reference audio}} \\
    Irodori-TTS v5 Small (ours) & \textbf{95.09} {\scriptsize$\pm$ 0.10} & \textbf{4.49} {\scriptsize$\pm$ 0.09} & \textbf{0.75} {\scriptsize$\pm$ 0.01} & \textbf{3.96} {\scriptsize$\pm$ 0.01} \\
    Fish Audio Drama 3~\cite{han2026drama3} & 92.88 {\scriptsize$\pm$ 0.10} & 9.00 {\scriptsize$\pm$ 3.45} & 1.49 {\scriptsize$\pm$ 0.38} & 5.94 {\scriptsize$\pm$ 0.12} \\
    Sarashina2.2-TTS~\cite{liu2026sarashina}$^{\dagger}$ & 90.02 {\scriptsize$\pm$ 0.26} & 10.71 {\scriptsize$\pm$ 1.25} & 3.67 {\scriptsize$\pm$ 0.28} & 7.93 {\scriptsize$\pm$ 0.43} \\
    T5Gemma-TTS~\cite{arata2026t5gemmatts} & 88.51 {\scriptsize$\pm$ 0.05} & 11.80 {\scriptsize$\pm$ 0.35} & 2.11 {\scriptsize$\pm$ 0.09} & 6.39 {\scriptsize$\pm$ 0.23} \\
    Fish Audio S2 Pro~\cite{liao2026fishs2} & 84.75 {\scriptsize$\pm$ 0.08} & 14.20 {\scriptsize$\pm$ 0.10} & 3.23 {\scriptsize$\pm$ 0.02} & 7.92 {\scriptsize$\pm$ 0.06} \\
    OmniVoice~\cite{zhu2026omnivoice} & 83.81 {\scriptsize$\pm$ 0.12} & 15.43 {\scriptsize$\pm$ 0.04} & 2.79 {\scriptsize$\pm$ 0.02} & 4.80 {\scriptsize$\pm$ 0.05} \\
    \midrule
    \multicolumn{5}{l}{\emph{With reference audio}} \\
    Irodori-TTS v5 Small (ours) & \textbf{95.00} {\scriptsize$\pm$ 0.06} & \textbf{4.65} {\scriptsize$\pm$ 0.06} & \textbf{0.73} {\scriptsize$\pm$ 0.01} & \textbf{3.85} {\scriptsize$\pm$ 0.03} \\
    Fish Audio Drama 3 & 94.03 {\scriptsize$\pm$ 0.10} & 5.77 {\scriptsize$\pm$ 0.08} & 0.87 {\scriptsize$\pm$ 0.01} & 4.48 {\scriptsize$\pm$ 0.03} \\
    Sarashina2.2-TTS & 91.49 {\scriptsize$\pm$ 0.69} & 8.65 {\scriptsize$\pm$ 1.49} & 2.50 {\scriptsize$\pm$ 1.40} & 5.62 {\scriptsize$\pm$ 0.14} \\
    Fish Audio S2 Pro & 89.72 {\scriptsize$\pm$ 0.08} & 10.25 {\scriptsize$\pm$ 0.06} & 1.53 {\scriptsize$\pm$ 0.01} & 5.42 {\scriptsize$\pm$ 0.06} \\
    T5Gemma-TTS & 89.38 {\scriptsize$\pm$ 0.15} & 12.15 {\scriptsize$\pm$ 1.65} & 1.81 {\scriptsize$\pm$ 0.17} & 6.11 {\scriptsize$\pm$ 0.28} \\
    OmniVoice & 84.10 {\scriptsize$\pm$ 0.05} & 15.04 {\scriptsize$\pm$ 0.06} & 2.31 {\scriptsize$\pm$ 0.02} & 4.86 {\scriptsize$\pm$ 0.04} \\
    Qwen3-TTS 1.7B~\cite{hu2026qwen3tts} & 72.32 {\scriptsize$\pm$ 0.18} & 30.77 {\scriptsize$\pm$ 0.66} & 4.40 {\scriptsize$\pm$ 0.08} & 7.41 {\scriptsize$\pm$ 0.10} \\
    Qwen3-TTS 0.6B~\cite{hu2026qwen3tts} & 60.46 {\scriptsize$\pm$ 0.16} & 61.88 {\scriptsize$\pm$ 19.97} & 8.67 {\scriptsize$\pm$ 1.92} & 10.32 {\scriptsize$\pm$ 0.55} \\
    \bottomrule
  \end{tabular}
\end{table}

Table~\ref{tab:jkyb} shows the results.
Irodori-TTS v5 has the highest reading accuracy in both conditions, 95.09\% without and
95.00\% with reference audio, and the lowest error rate on every other metric.
The second-best model in reading accuracy is Fish Audio Drama~3, with 92.88\% and
94.03\%.
The other models read more accurately when they are given reference audio with its
transcript, by up to five points for Fish Audio S2~Pro, whereas the accuracy of our
model is essentially unchanged.
A breakdown by type of reading is given in Appendix~\ref{app:results}.

\subsection{Voice Cloning and Reference Length}
\label{sec:eval-cloning}

\begin{table}[t]
  \centering
  \caption{Speaker similarity of Irodori-TTS v5 (40 steps) on JVS (100 speakers) for
  references of different total length. Cosine is the similarity to the centroid of ten
  held-out natural utterances of the speaker. Mean and standard deviation over five
  runs.}
  \label{tab:jvs}
  \small
  \begin{tabular}{lrrrr}
    \toprule
     & \multicolumn{2}{c}{CAM++} & \multicolumn{2}{c}{ERes2Net} \\
    \cmidrule(lr){2-3} \cmidrule(lr){4-5}
    Reference & Cosine $\uparrow$ & Top-1 (\%) $\uparrow$ & Cosine $\uparrow$ & Top-1 (\%) $\uparrow$ \\
    \midrule
    One clip & 0.694 {\scriptsize$\pm$ 0.001} & 93.96 {\scriptsize$\pm$ 1.04} & 0.686 {\scriptsize$\pm$ 0.001} & 90.60 {\scriptsize$\pm$ 0.40} \\
    About 30\,s & 0.771 {\scriptsize$\pm$ 0.001} & 99.60 {\scriptsize$\pm$ 0.14} & 0.760 {\scriptsize$\pm$ 0.001} & 98.48 {\scriptsize$\pm$ 0.46} \\
    About 60\,s & 0.779 {\scriptsize$\pm$ 0.001} & 99.84 {\scriptsize$\pm$ 0.26} & 0.768 {\scriptsize$\pm$ 0.001} & 99.16 {\scriptsize$\pm$ 0.38} \\
    120\,s & 0.787 {\scriptsize$\pm$ 0.001} & 99.92 {\scriptsize$\pm$ 0.11} & 0.774 {\scriptsize$\pm$ 0.001} & 99.56 {\scriptsize$\pm$ 0.26} \\
    \bottomrule
  \end{tabular}
\end{table}

The model accepts up to 120 seconds of reference audio, and
Table~\ref{tab:jvs} shows that it makes use of it.
With a single utterance the generated voice is identified as the right speaker in
94\% of the cases by CAM++ and in 91\% by ERes2Net.
With about 30 seconds of reference, the CAM++ similarity rises from 0.69 to 0.77 and
the identification exceeds 98\% with both encoders.
Both continue to improve up to 120 seconds, where the CAM++ similarity reaches 0.79 and
the identification exceeds 99.5\% with both encoders.
Most of the gain is thus obtained with the first 30 seconds.
The character error rate of Whisper transcripts of these samples stays between 2.7\%
and 2.9\% for all four lengths, so content accuracy changes little with the length of
the reference.

\subsection{Few-step Generation}
\label{sec:eval-fewstep}

\begin{table}[t]
  \centering
  \caption{Reading metrics of the rectified flow model and the MeanFlow model without
  reference audio, in percent; mean and standard deviation over five runs.}
  \label{tab:fewstep-reading}
  \footnotesize
  \setlength{\tabcolsep}{4pt}
  \begin{tabular}{lrrrrr}
    \toprule
     & & \multicolumn{2}{c}{JKYB-Parakeet} & \multicolumn{2}{c}{JSUT BASIC5000} \\
    \cmidrule(lr){3-4} \cmidrule(lr){5-6}
    Model & Steps & Reading acc. $\uparrow$ & Target Kana-CER $\downarrow$ & Sent.\ Kana-CER $\downarrow$ & Text CER $\downarrow$ \\
    \midrule
    Rectified flow & 40 & \textbf{95.09} {\scriptsize$\pm$ 0.10} & \textbf{4.49} {\scriptsize$\pm$ 0.09} & \textbf{3.18} {\scriptsize$\pm$ 0.02} & \textbf{6.82} {\scriptsize$\pm$ 0.04} \\
    Rectified flow & 4 & 92.16 {\scriptsize$\pm$ 0.11} & 6.76 {\scriptsize$\pm$ 0.13} & 4.97 {\scriptsize$\pm$ 0.16} & 8.85 {\scriptsize$\pm$ 0.24} \\
    MeanFlow & 4 & 94.72 {\scriptsize$\pm$ 0.08} & 4.77 {\scriptsize$\pm$ 0.10} & 3.37 {\scriptsize$\pm$ 0.01} & 7.05 {\scriptsize$\pm$ 0.11} \\
    \bottomrule
  \end{tabular}
\end{table}

\begin{table}[t]
  \centering
  \caption{Speaker similarity on JVS with CAM++ for the rectified flow model (RF) and
  the MeanFlow model (MF) at the given number of steps; mean and standard deviation over
  five runs. Results with ERes2Net are in Appendix~\ref{app:results}.}
  \label{tab:fewstep-jvs}
  \footnotesize
  \setlength{\tabcolsep}{4pt}
  \begin{tabular}{lrrrrrr}
    \toprule
     & \multicolumn{3}{c}{Cosine $\uparrow$} & \multicolumn{3}{c}{Top-1 (\%) $\uparrow$} \\
    \cmidrule(lr){2-4} \cmidrule(lr){5-7}
    Reference & RF 40 & RF 4 & MF 4 & RF 40 & RF 4 & MF 4 \\
    \midrule
    One clip & 0.694 {\scriptsize$\pm$ 0.001} & 0.330 {\scriptsize$\pm$ 0.007} & 0.686 {\scriptsize$\pm$ 0.002} & 93.96 {\scriptsize$\pm$ 1.04} & 26.48 {\scriptsize$\pm$ 1.97} & 92.12 {\scriptsize$\pm$ 0.64} \\
    About 30\,s & 0.771 {\scriptsize$\pm$ 0.001} & 0.240 {\scriptsize$\pm$ 0.002} & 0.756 {\scriptsize$\pm$ 0.001} & 99.60 {\scriptsize$\pm$ 0.14} & 17.72 {\scriptsize$\pm$ 0.99} & 98.64 {\scriptsize$\pm$ 0.55} \\
    About 60\,s & 0.779 {\scriptsize$\pm$ 0.001} & 0.204 {\scriptsize$\pm$ 0.004} & 0.764 {\scriptsize$\pm$ 0.001} & 99.84 {\scriptsize$\pm$ 0.26} & 12.60 {\scriptsize$\pm$ 1.71} & 99.08 {\scriptsize$\pm$ 0.11} \\
    120\,s & 0.787 {\scriptsize$\pm$ 0.001} & 0.185 {\scriptsize$\pm$ 0.002} & 0.773 {\scriptsize$\pm$ 0.001} & 99.92 {\scriptsize$\pm$ 0.11} & 11.16 {\scriptsize$\pm$ 1.33} & 99.44 {\scriptsize$\pm$ 0.26} \\
    \bottomrule
  \end{tabular}
\end{table}

We compare the MeanFlow model at four steps with the rectified flow model at 40 steps
and, as a reference point for the same cost in steps, at four steps.
A MeanFlow step is also cheaper than a rectified flow step, because it has no guidance
branches.

On the reading metrics (Table~\ref{tab:fewstep-reading}) the MeanFlow model stays close
to the 40-step model: reading accuracy on JKYB-Parakeet is 94.72\% against 95.09\%, and
Sentence Kana-CER on JSUT is 3.37\% against 3.18\%.
The rectified flow model at four steps is clearly worse, with 92.16\% and 4.97\%.

The difference is larger for voice cloning (Table~\ref{tab:fewstep-jvs}).
At four steps the rectified flow model breaks down when it is given reference audio:
the similarity falls below 0.34 for every reference length and decreases further as the
reference grows, and the character error rate of Whisper transcripts exceeds 60\%.
The MeanFlow model keeps most of the similarity of the 40-step model, for example 0.756
against 0.771 with about 30 seconds of reference, and with CAM++ it identifies the
speaker in more than 98\% of the cases from 30 seconds on.
Its character error rate stays between 3.0\% and 3.1\%.
The 40-step model remains slightly better on every metric.

\FloatBarrier
\section{Conclusion}
\label{sec:conclusion}
We described Irodori-TTS v5, a Japanese text-to-speech model that generates continuous
audio-VAE latents with a diffusion transformer trained by flow matching.
One model combines voice cloning, voice design, Style captions, tags, and continuation.
It rests on an audio VAE with a compact, semantically aligned latent and on training
data annotated by an audio language model.
Among the open models we compared, it reads kanji most accurately on JKYB-Parakeet, its
speaker similarity grows with the amount of reference audio, and a MeanFlow distillation
reduces sampling to four steps at a small cost in reading accuracy and speaker
similarity.

The evaluation in this report has clear limits.
All results are automatic metrics; we did not run a human evaluation of naturalness or
speaker similarity.
The controls that distinguish the model, that is, voice design, Style captions, and
tags, are described but not evaluated quantitatively, and their effect is not always
consistent in practice.
The model was also trained on English speech, but we evaluated only Japanese.
We leave these evaluations to future work, and release the code, the training
configurations, and the weights so that others can run them.

\bibliographystyle{unsrtnat}
\bibliography{references}

\clearpage
\appendix
\section{Hyperparameters}
\label{app:hparams}

Table~\ref{tab:parameters} gives the parameter counts of the released model,
Irodori-TTS v5 Small, Table~\ref{tab:hparams-model} its sizes, and
Table~\ref{tab:cfg} the default guidance settings.

\begin{table}[H]
  \centering
  \caption{Parameter counts of Irodori-TTS v5 Small. The audio VAE is a separate model
  and is not included.}
  \label{tab:parameters}
  \small
  \begin{tabular}{lr}
    \toprule
    Component & Parameters \\
    \midrule
    Text backbone                                     & 314.6\,M \\
    Caption backbone                                  & 314.6\,M \\
    Text, Voice, and Style projectors                 & $3 \times 1.7$\,M \\
    Speaker reference encoder                         & 60.5\,M \\
    Prefix encoder                                    & 60.5\,M \\
    Diffusion blocks                                  & 397.8\,M \\
    Timestep embedding, input/output projections, norms & 7.3\,M \\
    Duration Predictor                                & 26.5\,M \\
    \midrule
    Total                                             & 1{,}186.9\,M \\
    \bottomrule
  \end{tabular}
\end{table}

\begin{table}[H]
  \centering
  \caption{Model hyperparameters of Irodori-TTS v5 Small.}
  \label{tab:hparams-model}
  \small
  \begin{tabular}{llr}
    \toprule
    Component & Hyperparameter & Value \\
    \midrule
    Audio VAE latent        & Dimensions per frame       & 32 \\
                            & Frames per second          & 25 \\
    \midrule
    Text and caption backbones & Layers                  & 25 \\
                            & Hidden size                & 768 \\
                            & Vocabulary (with 14 control tokens) & 102{,}414 \\
    Projectors              & Output width (text, Voice, Style) & 512 \\
                            & Hidden ratio of the residual MLP & 2.0 \\
    \midrule
    Speaker reference and prefix encoders & Layers       & 8 \\
                            & Width                      & 768 \\
                            & Attention heads            & 12 \\
                            & MLP ratio                  & 2.6 \\
                            & Patch size (frames)        & 4 \\
    \midrule
    Diffusion transformer   & Layers                     & 12 \\
                            & Width                      & 1{,}280 \\
                            & Attention heads            & 20 \\
                            & MLP ratio                  & 2.875 \\
                            & Timestep embedding size    & 512 \\
                            & Rank of the adaptive normalization & 192 \\
    \midrule
    Duration Predictor      & Layers                     & 3 \\
                            & Width                      & 1{,}024 \\
                            & Dropout                    & 0.1 \\
    \midrule
    Limits                  & Frames per generation      & 1{,}500 (60\,s) \\
                            & Reference audio            & 120\,s \\
                            & Text tokens                & 1{,}024 \\
                            & Caption tokens (Voice, Style) & 256 each \\
    \bottomrule
  \end{tabular}
\end{table}

\begin{table}[H]
  \centering
  \caption{Default guidance scale $s_k$ and guidance interval of each condition.}
  \label{tab:cfg}
  \small
  \begin{tabular}{lcc}
    \toprule
    Guided condition & Scale $s_k$ & Guided for \\
    \midrule
    Text            & 3 & $t \ge 0.5$ \\
    Speaker         & 5 & $t \ge 0.5$ \\
    Voice caption   & 3 & $t \ge 0.7$ \\
    Style caption   & 5 & $t \ge 0.7$ \\
    Tags            & 5 & $t \ge 0.7$ \\
    \bottomrule
  \end{tabular}
\end{table}

Table~\ref{tab:hparams-train} lists the training settings of the three phases.

\begin{table}[H]
  \centering
  \caption{Training hyperparameters of the three phases. All phases use eight GPUs,
  bfloat16 autocast, Muon (momentum 0.95) for the weight matrices outside the pretrained
  backbones and AdamW ($\beta = (0.9, 0.999)$) for the backbones and the remaining
  parameters, weight decay 0.01, gradient clipping at 1.0, and a
  warmup-stable-decay schedule with cosine decay to 1\% of the peak learning rate.
  $^{\ast}$The value in parentheses applies to clips whose text contains a scoped tag.}
  \label{tab:hparams-train}
  \footnotesize
  \setlength{\tabcolsep}{4pt}
  \begin{tabular}{lrrr}
    \toprule
     & Phase 1 & Phase 2 & Phase 3 \\
     & Rectified flow & Duration Predictor & MeanFlow \\
    \midrule
    Trained parameters           & All but the predictor & Predictor & Diffusion transformer \\
    Global batch size (clips)    & 1{,}280 & 640 & 1{,}024 \\
    Steps                        & 1{,}000{,}000 & 208{,}953 & 50{,}000 \\
    Warm-up / stable steps       & 1{,}000 / 799{,}000 & 3{,}000 / 185{,}000 & 1{,}000 / 44{,}000 \\
    Peak learning rate           & $10^{-4}$ & $10^{-4}$ & $5 \times 10^{-5}$ \\
    Learning rate of the backbones & $10^{-5}$ & -- & -- \\
    \midrule
    Text dropout                 & 0.1 & 0 & 0 \\
    Tag dropout                  & 0.1 & 0.1 & 0.1 \\
    Speaker dropout              & 0.1 & 0.1 & 0.1 \\
    Voice caption dropout        & 0.1 & 0.1 & 1 (not used) \\
    Style caption dropout        & 0.1 (0.3)$^{\ast}$ & 0.1 & 0.1 (0.3)$^{\ast}$ \\
    Voice caption chosen over reference & 0.25 & 0.25 & 0 \\
    \midrule
    Flow time distribution       & logit-normal(0, 1) & -- & logit-normal(0.4, 1) \\
    Share of whole-clip reads & 0.9 & -- & 0.9 \\
    Reference length             & 1--120\,s & 1--120\,s & 1--120\,s \\
    Reads of clips over 30\,s per epoch & 4 & 4 & 4 \\
    Huber $\delta$               & -- & 0.1 & -- \\
    Teacher steps                & -- & -- & 40 \\
    Share of anchor rows ($r = t$) & -- & -- & 0.5 \\
    Teacher guidance scales      & -- & -- & text 3, tags 5, speaker 5, Style 5 \\
    \bottomrule
  \end{tabular}
\end{table}

\section{Baseline Inference Settings}
\label{app:baselines}

Table~\ref{tab:baselines} lists how each compared model was run for
Table~\ref{tab:jkyb}.
Sampling parameters are the defaults of each official implementation.
The reference utterance is \texttt{VOICEACTRESS100\_001} of speaker \texttt{jvs001} in
JVS (8.6 seconds).
Fish Audio Drama~3 does not accept a seed in the serving engine we used, so its five
runs are five unseeded runs.
Sarashina2.2-TTS officially requires reference audio; its results without reference use
the text-only mode of its library.

\begin{table}[H]
  \centering
  \caption{Inference settings of the compared models.}
  \label{tab:baselines}
  \footnotesize
  \setlength{\tabcolsep}{4pt}
  \begin{tabular}{llp{0.44\linewidth}}
    \toprule
    Model & Code (commit) and engine & Sampling settings \\
    \midrule
    Fish Audio Drama 3 & fish-speech (0f8a12e), SGLang-Omni & temperature 1.0, top-$p$ 0.9 \\
    Fish Audio S2 Pro & fish-speech (0f8a12e), SGLang-Omni & temperature 0.8, top-$p$ 0.8, top-$k$ 30, repetition penalty 1.1 \\
    Sarashina2.2-TTS & sarashina2.2-tts (e0ac9c9), vLLM & temperature 0.9, top-$p$ 0.95, top-$k$ 50 \\
    OmniVoice & OmniVoice (e3c7218), PyTorch & 32 steps, guidance scale 2.0, language set to Japanese \\
    T5Gemma-TTS & T5Gemma-TTS (65244b6), PyTorch & temperature 0.8, top-$p$ 0.9, top-$k$ 30, language set to Japanese \\
    Qwen3-TTS 0.6B / 1.7B & Qwen3-TTS (022e286), PyTorch & temperature 0.9, top-$k$ 50, repetition penalty 1.05, language set to Japanese \\
    Irodori-TTS v5 Small & Irodori-TTS (671c62b), PyTorch & 40 steps, guidance scales of Table~\ref{tab:cfg}, no captions or tags \\
    \bottomrule
  \end{tabular}
\end{table}

\section{Additional Results}
\label{app:results}

Table~\ref{tab:jkyb-breakdown} breaks the reading accuracy of Table~\ref{tab:jkyb} down
by the type of reading, and Table~\ref{tab:fewstep-jvs-eres} gives the speaker
similarity of Table~\ref{tab:fewstep-jvs} with ERes2Net.

\begin{table}[H]
  \centering
  \caption{Reading accuracy on JKYB-Parakeet by type of reading, in percent: on'yomi,
  kun'yomi, and the special readings of the appendix of the joyo kanji table.}
  \label{tab:jkyb-breakdown}
  \small
  \begin{tabular}{lrrrrrr}
    \toprule
     & \multicolumn{3}{c}{Without reference} & \multicolumn{3}{c}{With reference} \\
    \cmidrule(lr){2-4} \cmidrule(lr){5-7}
    Model & On & Kun & Special & On & Kun & Special \\
    \midrule
    Irodori-TTS v5 Small & 94.29 & 96.41 & 88.60 & 94.27 & 96.23 & 88.76 \\
    Fish Audio Drama 3   & 91.40 & 95.25 & 82.04 & 93.29 & 95.56 & 83.01 \\
    Sarashina2.2-TTS     & 89.15 & 91.74 & 78.33 & 90.76 & 93.12 & 78.44 \\
    Fish Audio S2 Pro    & 83.12 & 87.90 & 64.03 & 89.19 & 91.54 & 69.95 \\
    T5Gemma-TTS          & 87.65 & 91.19 & 60.75 & 88.82 & 91.67 & 62.53 \\
    OmniVoice            & 83.97 & 85.43 & 54.09 & 84.36 & 85.76 & 52.10 \\
    Qwen3-TTS 1.7B       & --    & --    & --    & 73.47 & 73.28 & 34.84 \\
    Qwen3-TTS 0.6B       & --    & --    & --    & 63.00 & 59.95 & 20.54 \\
    \bottomrule
  \end{tabular}
\end{table}

\begin{table}[H]
  \centering
  \caption{Speaker similarity on JVS with ERes2Net for the rectified flow model (RF) and
  the MeanFlow model (MF); mean and standard deviation over five runs.}
  \label{tab:fewstep-jvs-eres}
  \footnotesize
  \setlength{\tabcolsep}{4pt}
  \begin{tabular}{lrrrrrr}
    \toprule
     & \multicolumn{3}{c}{Cosine $\uparrow$} & \multicolumn{3}{c}{Top-1 (\%) $\uparrow$} \\
    \cmidrule(lr){2-4} \cmidrule(lr){5-7}
    Reference & RF 40 & RF 4 & MF 4 & RF 40 & RF 4 & MF 4 \\
    \midrule
    One clip & 0.686 {\scriptsize$\pm$ 0.001} & 0.277 {\scriptsize$\pm$ 0.005} & 0.676 {\scriptsize$\pm$ 0.001} & 90.60 {\scriptsize$\pm$ 0.40} & 21.40 {\scriptsize$\pm$ 1.56} & 88.20 {\scriptsize$\pm$ 0.86} \\
    About 30\,s & 0.760 {\scriptsize$\pm$ 0.001} & 0.185 {\scriptsize$\pm$ 0.001} & 0.744 {\scriptsize$\pm$ 0.001} & 98.48 {\scriptsize$\pm$ 0.46} & 13.80 {\scriptsize$\pm$ 0.91} & 97.92 {\scriptsize$\pm$ 0.41} \\
    About 60\,s & 0.768 {\scriptsize$\pm$ 0.001} & 0.150 {\scriptsize$\pm$ 0.002} & 0.751 {\scriptsize$\pm$ 0.001} & 99.16 {\scriptsize$\pm$ 0.38} & 9.64 {\scriptsize$\pm$ 1.40} & 98.04 {\scriptsize$\pm$ 0.59} \\
    120\,s & 0.774 {\scriptsize$\pm$ 0.001} & 0.130 {\scriptsize$\pm$ 0.003} & 0.759 {\scriptsize$\pm$ 0.001} & 99.56 {\scriptsize$\pm$ 0.26} & 9.00 {\scriptsize$\pm$ 0.91} & 98.60 {\scriptsize$\pm$ 0.40} \\
    \bottomrule
  \end{tabular}
\end{table}

\end{document}